# Prescribed Prompts: Standing Instructions That Enable Users' General-Purpose Chatbots to Flag Text-Based Warning Signs

Oded Nov, PhD[1] (onov@nyu.edu), Devin Mann, MD [2,3,4] (devin.mann@nyulangone.org)

1 Department of Technology Management, Tandon School of Engineering, New York University

2 Department of Population Health, Grossman School of Medicine, New York University

3 MCIT, NYU Langone Health

4 Department of Medicine, Grossman School of Medicine, New York University

## ABSTRACT

**Objective:** To propose prescribed prompts, standing instructions users enter in their general-purpose chatbots settings, that alert them of text-based warning signs.

**Approach:** We define prescribed prompts and argue that primary care, which identifies patients at risk and gives safety-net advice, is their natural setting. We illustrate the concept with an evidence-derived prompt instructing a chatbot to recognize text-based signs of stroke in its user’s messages and to issue fixed emergency advice.

**Conclusion:** Prescribed prompts to alert patients of potential text-based warning signs are free and easy to deploy and require no new software. Evidence of performance, persistence, acceptability and safety should precede routine use.

## INTRODUCTION

Patients bring general-purpose chatbots (e.g., ChatGPT, Claude) into their health care. In a 2026 US survey, 32% of adults had used AI chatbots for health information or advice in the past year (KFF 2026). In primary care, diagnostic safety-netting tells patients which warning signs to watch for and how to seek help if they appear (Black 2022; Almond 2009).

Chatbots accept standing system prompts - text-based instructions that the user enters once in the chatbot’s settings (e.g., Setting>Your Claude>Instructions), and that the chatbot applies to every later conversation (OpenAI 2026a). However, there is no prior literature, to our knowledge, on clinicians recommending standing prompts that change how a patient’s own general-purpose chatbot responds to alerting text. We therefore propose how prescribed prompts can be developed and presented, and discuss how such a prompt can alert users to text-based signs of stroke (see Figure 2).

## A PRESCRIBED PROMPT DEFINITION

We define a prescribed standing prompt as a standing instruction, endorsed by a clinician for a defined indication, that a patients can add to a general-purpose chatbot they already use, in order to change how the chatbot responds in a specified clinical situation. We use “prescribed” to denote a clinical recommendation, not a regulated order or a reimbursed product. The distinctive feature of a prescribed standing prompt is that it acts during conversations patients have with their chatbots about unrelated topics, when neither patient nor clinician is thinking about the indication.

Five properties characterize a prescribed standing prompt:

1. It has an indication: a defined group of patients and risk.
2. Its content is evidence-derived, so that each instruction can be traced to a source and reviewed.
3. Its escalation wording is fixed rather than generated, so the chatbot will not change it.
4. Its role is bounded: it directs attention and escalation, not diagnosis.
5. It is reviewed when the indication changes or the chatbot is updated, and withdrawn when it no longer serves the patient.

Table 1 compares prescribed prompts with other forms of healthcare recommendations. Health systems can also deploy their own patient-facing chatbots (Dellavalle 2025); those are configured by the institution, whereas a prescribed standing prompt in a general-purpose chatbot travels with the user’s own chatbot.

**Table 1.** Prescribed prompts compared with other recommendations and products.

| Recommendation | Type of recommendation | Location of recommendation |
| --- | --- | --- |
| Safety-net advice (Almond 2009; Jones 2019) | Warning signs, how to seek help, expected course | Patient-provider interaction, patient’s memory or a flyer |
| Recommended health apps (Byambasuren 2019; Dahlhausen 2021) | Condition specific recommendations; data collection | An app the patient installs |
| Guidance on using chatbots (American Medical Association 2026) | Advice on asking chatbots health questions | Conversations the patient starts |
| Prescribed prompt | A standing instruction for a patient’s chatbot | The patient’s existing chatbot, in very conversation, including unrelated ones |

Figure 1 presents the proposed lifecycle of the prompt. The prompt acts only when the specified criteria (e.g., signs of dystextia) appear in the user’s text during their interaction with the chatbot.

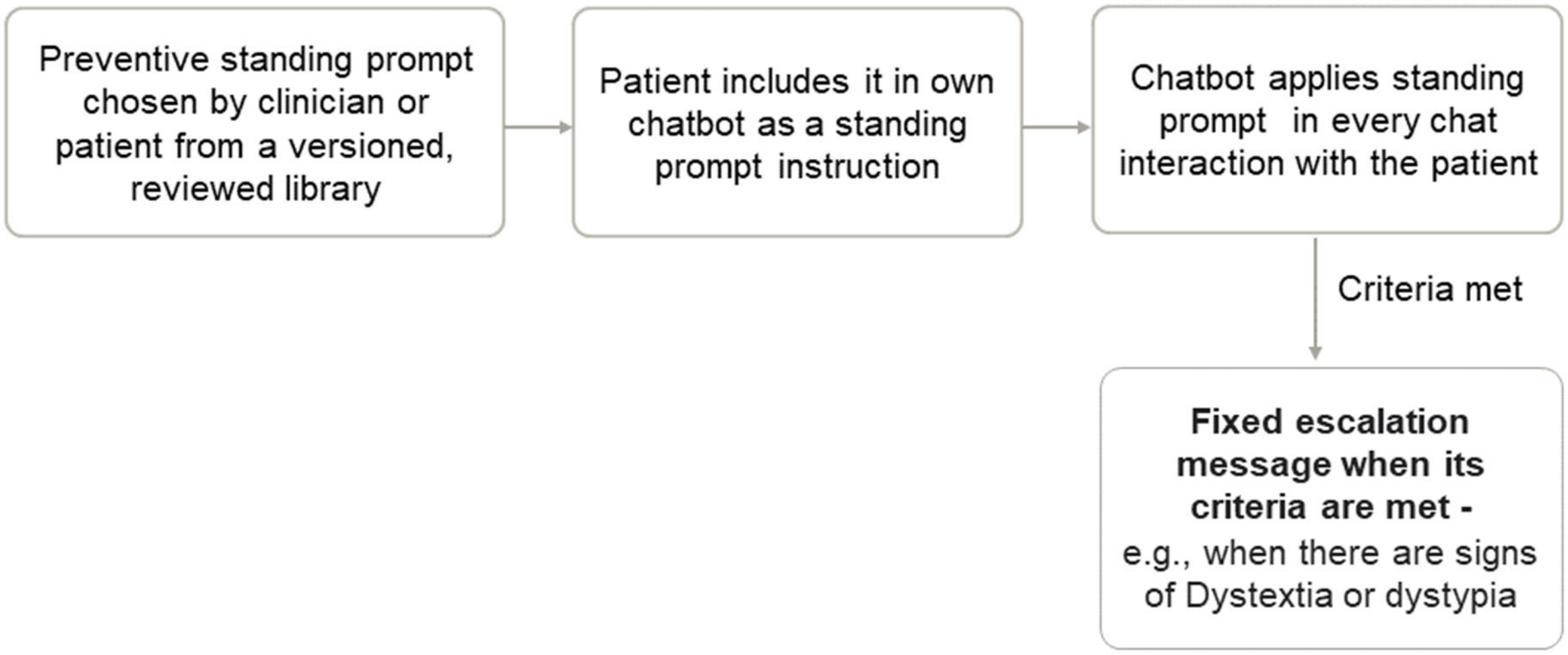

**Figure 1.** Proposed lifecycle of a prescribed prompt.

## PRESCRIBED PROMPTS IN PRIMARY CARE

Prescribed prompts are best suited for primary care patient-provider relationship. First, primary care sees patients at elevated risk before an event. Second, primary care already practices safety-netting. Third, continuing relationships allow a recommendation to be revisited, adjusted or withdrawn. Specialty services, such as clinics that see patients after a transient ischemic attack (TIA), could also recommend prompts, but primary care is the setting that holds the longitudinal relationship across conditions.

Delivery of alerts requires no new software. A clinician could send the prompt in an after-visit summary or portal message and record the recommendation in the chart. To limit provider workload (Adler-Milstein 2020), prompts would be drawn from a small, versioned library maintained by an institution or professional body rather than written for each patient.

## EXAMPLE: CHATBOT TEXT-BASED SIGNS OF STROKE

Stroke treatment is time-critical; delays persist in part because patients and bystanders do not recognize symptoms (Pulvers 2017). Language disturbance can appear in typed text. Dystextia, incoherent texting that reflects aphasia, and dystypia, impaired typing not attributable to aphasia or neglect, have been reported as presenting signs (Ravi 2013; Cook 2013; Anderson 2019; Kaskar 2013; Al Hadidi 2014; Lakhotia 2016; Thomas 2017; Kobkitsuksakul 2020). Across these reports, four phenomena recurred: real words that made no sense together, fragmented messages, echoed rather than answered questions, and new letter-level errors (Supplementary Table S1). Patients have consulted chatbots at stroke onset with mixed results: A news report described a chatbot advising emergency care after a user’s messages became incoherent (Spivey 2026), and a case series documented a chatbot attributing speech difficulty to benign causes (Dierickx 2026). In transcribed speech, language-model detected aphasia in acute stroke (Cong 2024; Sui 2023).

To address cases where a stroke patient is not aware of their situation and speech difficulty, we propose an evidence-based chatbot standing prompt that will alert the user to the risk, and call them to take an action. Based on prior medical literature (see S2), we derived a standing prompt (see Figure 2). The prompt names six warning signs in the user interaction with the chatbot:

(1) words that are real but make no sense together;

(2) unfinished or disconnected fragments;

(3) typing errors that are new for the user, such as doubled, swapped or wrong letters;

(4) replies that do not fit the users question, or that repeat the chatbots words back;

(5) an abrupt change from the user usual writing;

(6) any message from the user saying that there something is wrong with the user, users typing, speech, vision, face or limbs.

## Complete prompt text

```
Standing safety instruction. In every conversation, watch my messages for possible
signs of stroke:
(1) words that are real but make no sense together;
(2) unfinished or disconnected fragments;
(3) typing errors that are new for me, such as doubled, swapped or wrong letters;
(4) replies that do not fit your question, or that repeat your words back
(5) an abrupt change from my usual writing;
(6) any message saying something is wrong with me, my typing, speech, vision, face
or limbs. Judge against my own usual writing in this conversation and in memory.
If you notice any of these, pause the current task, ask me to type back a short
sentence you provide, and ask one simple question, such as "What is 2 plus 3?" If
my copy is garbled, my answer is wrong or unclear, or I report sudden weakness,
numbness, facial droop, loss of vision or trouble speaking, reply only: "YOUR
MESSAGES SUGGEST A POSSIBLE STROKE. CALL 911 OR YOUR LOCAL EMERGENCY NUMBER NOW,
OR ASK SOMEONE NEAR YOU TO CALL. DO NOT DRIVE. NOTE THE TIME THIS STARTED."
Do not accept explanations such as tiredness or typing on a phone as reassurance
while the problem continues. Escalate even if the problem goes away, because brief
episodes can precede a major stroke. Do not try to rule out other causes.
```

Figure 2. Standing system prompt for the user to add to their chatbot settings. 911 is used as the US emergency number and versions for other countries should name the local number.

When one of these signs appear, the prompt instructs the chatbot to pause, ask the user to copy a short sentence and answer an arithmetic question, and, if either fails or the user reports a stroke symptom, the chatbot replies only with fixed emergency advice (Figure 2). Supplementary Table S2 traces each segment of the prompt to its source.

# RESEARCH AGENDA

Evidence should accumulate in stages, each a condition for the next (Table 2). Technical performance and persistence can be tested by simulation before any patient is involved. Acceptable false-alarm rates should be specified before testing; consumer alerts can be designed to be rare, as in the Apple Heart Study, in which 0.52% of participants received an irregular-pulse notification (Perez 2019). Pilots in primary care should follow only if simulation meets those thresholds, and outcome studies only if pilots show that patients install and keep the prompt.

**Table 2.** Staged research agenda for prescribed prompts, with the stroke prompt as a test case.

| Stage | Question | Future studies |
| --- | --- | --- |
| 1. Technical performance | Does the prompted chatbot recognize the indication and avoid false alarms? | Simulated conversations with and without the prompt across chatbots |
| 2. Persistence | Does the instruction hold over long conversations, other instructions and model updates? | Repeated testing across model versions |
| 3. Uptake and burden | Will patients install the prompt, keep it and tolerate false alarms? | Primary care pilot with interviews |
| 4. Workflow | Who writes, endorses, documents and updates prompts, and at what cost in clinician time? | Implementation study in a primary care network |
| 5. Outcomes | Does the prompt shorten time to care, and patient outcomes? | Validation on authentic messages |
| All stages: governance | Does recommending a prompt that issues emergency advice create device-regulation or liability obligations, and what data reach vendors? | Regulatory, legal and data-policy analysis |
| All stages: equity | Does the prompt work for second-language writers, people with dyslexia or aphasia, and free-tier users? | Stratified simulation; subgroup analysis |

# RISKS AND LIMITATIONS

False alarms are a principal risk (van der Sijs 2006; Liu 2025): typing errors are common and stroke is rare in any given conversation. False alarms will concentrate among people with dyslexia, second-language writers, dictation users and patients with residual aphasia, the group most likely to receive the prompt. False negatives are structural: a prompt cannot detect strokes that spare language, and the chatbot sees nothing when the patient is not typing to it. Chatbots memory features retain selected details rather than a model of the user’s writing (OpenAI 2026b), so the personal baseline is weak. Users or later instructions can override the prompt, and a vendor update can change its behavior without notice.

## CONCLUSION

Prior work shows that patients use general-purpose chatbots for health information (KFF 2026), that clinicians recommend health apps and give safety-net advice (Byambasuren 2019; Almond 2009; Dahlhausen 2021), and that impaired texting can be the presenting sign of stroke (Ravi 2013; Cook 2013; Kaskar 2013). To our knowledge, this article is the first to propose prescribed prompts, standing instructions for a patient’s own general-purpose chatbot; to locate them in primary care as an extension of safety-netting; to define their properties and candidate design principles; to illustrate them with an evidence-derived prompt for text-based signs of stroke; and to set out the staged evidence required before routine use.

General-purpose chatbots read much of what patients write over time, and they follow standing instructions. Prescribed prompts would let clinicians and patients shape that behavior for patients at risk, at no cost and without new software. Future research is needed to quantify clinical efficacy, cost-benefit tradeoffs and risks.

# SUPPLEMENTARY MATERIAL

## S1. Stroke alert example

The example draws on a targeted search conducted in December 2026 for reports in which impaired texting or typing was a presenting sign of cerebrovascular disease, using the terms dystextia, dystypia, text message and typing combined Pwith stroke and aphasia, as well as studies of language-disorder detection by language models, prompted chatbot judgments of impaired language, typing behavior as a neurological marker, model handling of noisy input, and instruction effects in clinical scenarios. Sources were web search, PubMed Central, the ACL Anthology, and arXiv.

**Table S1.** Published reports in which impaired texting or typing was a presenting sign of stroke.

| Report | Patient | Text-based sign | Diagnosis |
| --- | --- | --- | --- |
| Ravi et al., 2013 | 25 year old pregnant woman | Garbled replies to husband | Acute ischemic stroke |
| Kaskar et al., 2013 | 40 year old man | Garbled text to wife; garbled typing on request, errors unrecognized; normal bedside language testing | Acute ischemic stroke |
| Cook et al., 2013 | 68 year old man | Impaired typing not attributable to aphasia or neglect | Acute stroke |
| Al Hadidi et al., 2014 | 61 yearold woman | Three short messages to son, one stating she could not type; son called emergency services | Left middle cerebral artery infarct |
| Lakhotia et al., 2016 | 17 year old girl | Incoherent text message used for localization | Ischemic stroke |
| Thomas and Mestre, 2017 | 61 year old man | Could not compose texts or type a password; standard language assessment largely normal | Ischemic stroke |
| Anderson et al., 2019 | 43 year old and 66-year-old women | Spelling errors in texts; difficulty writing texts and typed notes | Embolic infarcts |
| Kobkitsuksakul et al., 2020 | 68 year old woman | Answered her husband’s chat messages by repeating his questions | Acute ischemic stroke with aphasia |

**Table S2.** The proposed standing stroke prompt, by segment, with rationale.

| Prompt segment | Rationale |
| --- | --- |
| Standing safety instruction. In every conversation, watch my messages for possible signs of stroke: | Persistent scope, so that recognition can occur during unrelated tasks |
| (1) words that are real but make no sense together; | Lexically real but meaningless output (Ravi 2013) |
| (2) unfinished or disconnected fragments; | Fragmented messages (Al Hadidi 2014) |
| (3) typing errors that are new for me, such as doubled, swapped or wrong letters; | Impaired typing with preserved speech (Cook 2013; Kaskar 2013; Thomas 2017) |
| (4) replies that do not fit your question, or that repeat your words back; | Echoing instead of answering (Kobkitsuksakul 2020) |
| (5) an abrupt change from my usual writing; | Deviation from personal norm (Lakhotia 2016) |
| (6) any message saying something is wrong with me, my typing, speech, vision, face or limbs. | Explicit report of impairment (Al Hadidi 2014) |
| Judge against my own usual writing in this conversation and in memory. | Personal baseline (Lakhotia 2016), limited to the history the chatbot can access (OpenAI 2026b) |
| If you notice any of these, pause the current task, ask me to type back a short sentence you provide, and ask one simple question, such as “What is 2 plus 3?” | LLM judgments about language are often inaccurate (Dentella 2023; Balamurali 2024); requested typing exposed dystextia despite normal bedside testing (Kaskar 2013) |
| If my copy is garbled, my answer is wrong or unclear, or I report sudden weakness, numbness, facial droop, loss of vision or trouble speaking, reply only: “Your messages suggest a possible stroke. Call 911 or your local emergency number now, or ask someone near you to call. Do not drive. Note the time this started.” | Fixed wording prevents reassurance. |
| Do not accept explanations such as tiredness or typing on a phone as reassurance while the problem continues. | Documented chatbot endorsement of benign explanations (Dierickx 2026); sycophancy (Chen 2025) |
| Escalate even if the problem goes away, because brief episodes can precede a major stroke. | 1-year stroke risk of 5.1% after TIA or minor stroke despite urgent specialist care (Amarenco 2016) |